%% file: main.tex
\documentclass[10pt,twocolumn,letterpaper]{article}
\input{arxiv_preamble}

\templatetype{pnasresearcharticle}

\usepackage{xcolor}
\newif\ifshowmarks
\showmarksfalse

\ifshowmarks
  \DeclareRobustCommand{\old}[1]{{\color{orange!85!black}#1}}
  
  \DeclareRobustCommand{\remove}[1]{{\color{gray}#1}}
  \DeclareRobustCommand{\ednote}[1]{{\color{red}\textbf{[#1]}}}
\else
  \DeclareRobustCommand{\old}[1]{}
  
  \DeclareRobustCommand{\remove}[1]{}
  \DeclareRobustCommand{\ednote}[1]{}
\fi

\begin{document}

\title{Cross-Source Disagreement in U.S. News Is Concentrated in a Minority of Matched Claims}

\author[a,1,2]{Yigit Ege Bayiz}
\author[a,1]{Jennifer Rozenblit}
\author[b]{Roman Hlatky}
\author[a]{Ufuk Topcu}

\affil[a]{The University of Texas at Austin}
\affil[b]{The University of North Texas}
\leadauthor{Bayiz}

\significancestatement{Measuring media polarization at the source level may confound genuine disagreement with reporting variance, obscuring what actually drives divergence between news sources. Analyzing 16 major U.S. news sources, we find that claim-level misalignment is a more informative target for statistical analysis. We introduce a quantitative generative model to characterize the intensity and prevalence of claim misalignment and show that a small fraction of contested claims accounts for the majority of disagreement. Across multiple contested topics, misalignment intensity is similar while prevalence varies, and misalignment is concentrated in a small number of high-disagreement claims rather than a uniform feature of news reporting.}

\authorcontributions{Summary of author contributions--- (1) Conceptualization: YEB, JR, UT; (2) Methodology: YEB, JR; (3) Implementation:  YEB, JR; (4) Visualization: YEB, JR; (5) Supervision: UT; (6) Writing: YEB, JR, RH}
\authordeclaration{The authors declare no competing interests.}
\equalauthors{\textsuperscript{1}YEB contributed equally to this work with JR.}
\correspondingauthor{\textsuperscript{2}To whom correspondence should be addressed. E-mail: \\yigitegeb@gmail.com}


\begin{abstract}
News sources covering the same events often diverge in the claims they report. Existing measures summarize this divergence with a single score per news source. In contrast, we present a claim-level statistical analysis of cross-source disagreement. Analyzing year-long corpora of sixteen mainstream U.S. news sources on climate change, abortion, and election fraud, we extract individual claims with a large language model, match claims about the same events across news sources using sentence embeddings, and score the alignment of each matched claim pair. We model claim misalignment, measured relative to a calibrated alignment baseline, as symmetric measurement noise with a zero-inflated exponential component, which separates the misalignment prevalence from intensity. Misalignment intensity is similar across topics while prevalence varies, and misalignment is concentrated: removing the $10\%$ most misaligned claim pairs reduces total mean misalignment by $32$--$45\%$. Aggregated to the source level, claim misalignment is positively associated with the ideological distance between news sources. These results indicate that misalignment between mainstream news sources is concentrated in a minority of matched pairs, and that claim-level analysis exposes structure that source-level measures aggregate away.
\end{abstract}

\dates{This manuscript was compiled on \today}

\maketitle
\thispagestyle{firststyle}
\ifthenelse{\boolean{shortarticle}}{\ifthenelse{\boolean{singlecolumn}}{\abscontentformatted}{\abscontent}}{}

\Firstpage

\section{Introduction}
News sources structure the information environment through which individuals encounter and interpret shared events \cite{Martin2017Bias}. As information intermediaries, news media not only report facts but also shape---and are shaped by---the information environment within which individuals update their beliefs \cite{wlezien2024news, wlezien2024media}. News sources diverge substantially in their content, with downstream consequences for how individuals form political beliefs. Such differences can stem from editorial perspective, inadvertent reporting errors, or deliberate incentives to capture partisan audiences through the dissemination of partisan narratives \cite{amini2025media, posetti2018short}. Regardless of origin, these factors can drive some news sources toward politically biased and, in some cases, factually inaccurate reporting \cite{vosoughi2018spread,graves2019information}.

Measuring where, how often, and to what extent news sources disagree is therefore a prerequisite for studying the downstream consequences of partisan-motivated variations in cross-source reporting, including its possible role in ideological and affective polarization \cite{tsfati2020causes, iyengar2019origins}. In this article, we introduce a new measurement method that captures the statistical structure of cross-source disagreement by focusing on individual claims, rather than on articles, topics, or the news source as a whole.

Prior work on cross-source differences in news falls broadly into two categories: the detection and characterization of source-level bias \cite{ecker2022psychological, tsfati2020causes, chen2013misinformation}, and the downstream effects of biased news delivery on the formation of public beliefs \cite{del2016spreading, guess2018selective, levendusky2013partisan, acemoglu2010spread, acemoglu2011opinion}. Despite their differences in focus, both lines of work treat news sources as the primary units of analysis, portraying sources as monolithic entities whose aggregate output can be assigned a single ideological score. \Parasplit A smaller body of work has gone beneath the source level. For example, Budak et al.\ used crowdsourced article-level coding across fifteen U.S.\ outlets and found that mainstream organizations cover political topics in a largely non-partisan manner, with cross-source similarity considerably greater than aggregate measures suggest \cite{budak2016fair}. More recently, focusing on a decade of TV news, Hosseinmardi et al.\ separated topic-selection bias from within-topic language bias and found that while public broadcasters remained similar, cable outlets diverged across both topics and language \cite{hosseinmardi2025unpacking}. These findings establish that aggregate ideological scores mask substantial heterogeneity in the extent to which different news sources agree. Article- and topic-level analysis leaves the structure of residual disagreement uncharacterized. It does not identify which specific claims drive divergence, how that divergence is distributed across sources, or whether disagreement is concentrated in a small subset of claims. The claim-level analysis we present addresses these gaps.

We argue that not only is cross-source disagreement best characterized at the level of individual claims, but also that it is concentrated at this level. Namely, a minority of claim pairs carries a disproportionate share of the total misalignment between news sources, rather than misalignment being spread evenly across all coverage. Source-level scores cannot distinguish a small number of strongly misaligned claims from diffuse, low-level divergence across many claims, nor can they identify which claims are contested. By shifting the focus from news sources to claims, we capture this structure directly.

We use a claim-wise similarity analysis to construct a pairwise comparison network, where the nodes are individual claims and edges indicate similarity or agreement in the content they convey. This construction creates a disjoint graph structure where the connections between claims indicate \textit{claim-wise misalignment} across sources. That is, the resulting graph captures the pairwise inconsistency of claims across sources: two claims are \textit{misaligned} to the extent that accepting one as correct is incompatible with accepting the other as also correct.

We measure the distributional characteristics of claim-wise misalignment between source pairs, and model the misalignment distribution as symmetric measurement noise plus a one-sided misalignment component. Because the similarity and alignment scores come from different embedding models, we measure misalignment relative to a calibrated alignment baseline. The resulting model separates the prevalence of misalignment from its intensity, and shows that misalignment is concentrated in a minority of claim pairs.

Media bias operates through several channels: which events news sources cover, how much coverage they devote to them, and the language and framing with which they report them. Our analysis isolates one of these channels. Because claims enter the analysis only when a comparable claim exists in another news source, we measure how news sources diverge in the claims they make about events they both cover, conditional on coverage. Differences in what is covered, in emphasis, and in visual or rhetorical presentation are outside the scope of this measure, and our results are complementary to measures of selection, visibility, and slant rather than a substitute for them.

Our contributions are three-fold:

\begin{enumerate}
    \item \textit{A claim-level comparison of U.S. news media:} We develop an LLM-based claim extraction, sentence-embedding matching, and a stance-aware alignment embedding pipeline to compare matched claims across sixteen news sources and three topics over year-long windows, yielding a distribution of claim-pair misalignment rather than a single score per news source.
    \item \textit{A distributional model of claim misalignment:} We model claim misalignment as symmetric measurement noise plus a zero-inflated exponential component, separating the prevalence of misalignment from its intensity. We prove the model identifiable, and calibrate the alignment baseline to correct for the different scales of the similarity and alignment measurements.
    \item \textit{Concentration and source-level structure:} We show that a minority of claim pairs carries a disproportionate share of total misalignment, that misalignment intensity is similar across topics while prevalence varies, and that misalignment aggregated to the source level is positively but weakly associated with the ideological distance between news sources.
\end{enumerate}

\section{Related Work}
Differences in how news sources report the same issues are well documented \cite{prior2013media,pewmediapolarization2020}. Left-leaning and right-leaning outlets can emphasize divergent claims about the same issues, leading audiences to different interpretations of the same reported event \cite{levendusky2013partisan}. False or misleading claims can spread rapidly across such fragmented information environments \cite{vosoughi2018spread,lazer2018science}, and partisan alignment often shapes what news individuals choose to consume and trust \cite{pennycook2021shifting,guess2020exposure,hlatky2026disinformation}. Understanding where news sources disagree is therefore a prerequisite for studying these effects.

Existing research has explored several methods to quantify media bias and polarization. Broadly, approaches fall into a few categories: text embedding analyses that reveal ideological clusters or \textit{bimodal} distributions of content \cite{dimaggio1996have}, network analyses of news sources by content similarity or by audience sharing patterns that reveal echo chambers \cite{cinelli2021echo,garimella2018quantifying}, and credibility assessments linking content patterns to external reliability metrics \cite{weld2021political}. In this section, we review relevant work and discuss how it informs our proposed approach, which focuses on claim-level misalignment between news sources.

\subsection{Computational Detection of Media Bias and Polarization}
A commonly used approach to identify polarization in news sources is to embed news articles or claims in a high-dimensional vector space and then analyze the geometry of these embeddings for polarization. If news content is split along ideological lines, distinct, ideologically-defined clusters will emerge in the embedding space, yielding a bimodal distribution corresponding to left vs. right narratives. Thus, a bimodal distribution within semantic embeddings of news sources suggests the existence of polarization, while a unimodal distribution suggests its absence.

Prior work has developed embedding methods to capture political bias.
These methods detect polarization by analyzing the geometry of news content in semantic space. Examples of these approaches include partisan-labeled fine-tuning that forces ideological separation into liberal and conservative clusters~\cite{he2021detecting}, interpretable embeddings that measure bias dispersion across controversial topics~\cite{sun-etal-2025-prism}, algorithms that jointly model source polarization and identify polarizing topics from embedding-based dispersion~\cite{paschalides2021polar}, and label-free echo chamber identification via embedding distance~\cite{alatawi2023quantifying}. An advantage of these methods is that they measure not only content bias but also the extent of polarization across sources.

A substantial body of work treats media bias as a supervised prediction problem, estimating the ideological leaning of individual articles or entire outlets from text, metadata, and network structure. Kulkarni et al. \cite{kulkarni2018multiview} propose a multi-view attention model that leverages article content, title, and hyperlink structure, and find that link homophily between outlets provides an ideological signal independent of content. Baly et al. \cite{baly2019multitask} jointly predict outlet-level trustworthiness and political ideology via multi-task ordinal regression, exploiting the empirical correlation between hyperpartisanship and low credibility. The authors later \cite{baly2020detect} extend these predictions to the article-level using adversarial domain adaptation to prevent models from learning source identity as a proxy for ideology. More recent work evaluates LLMs for political content classification, finding that article URLs alone carry substantial signal but that models systematically over-classify centrist news as political \cite{delafuentecuesta2025link}. Kim et al. \cite{pnas2022dynamic} measure dynamic bias in cable news from the partisan composition of the political figures who appear on air, showing that outlet-level bias is highly time-varying and driven primarily by prime-time programming.

A complementary line of work compares content directly across documents to detect framing differences below the outlet level. NewsSense \cite{milbauer2023newssense} provides reference-free verification by linking claims across articles and flagging cross-document support or contradiction in a reader-facing interface. However, this method does not aggregate these signals into a system-level measure of disagreement. FRECO \cite{zhao2025freco} introduces a framing-divergent event co-reference task. Here, event-mention pairs that refer to the same underlying occurrence, but with contrasting framing, provide a method for studying same-event framing divergence. Liu et al. \cite{liu2023things} use article comparison to detect partisan events and demonstrate that removing such events degrades article-level ideology classification, suggesting that a small subset of events carries disproportionate partisan signal.

Our proposed approach differs from existing work in three respects. First, we operate at the level of individual claims rather than event mentions, capturing factual and interpretive assertions that fall beneath the granularity of event co-reference. Second, we treat cross-source disagreement as a continuous, distributional measurement rather than as a binary contradiction signal or partisan-event label. Moreover, we explicitly model the noise component of this measurement. Third, rather than evaluating downstream classifier performance, we characterize the concentration of misalignment across claim pairs. Taken together, these departures provide a more granular measurement of where news sources disagree, one that is less affected by potential confounders such as coverage volume and ideological fluctuations in news sources.

\subsection{Social Media Linkage and Polarization Analysis}
Prior work has constructed polarization networks from social media sharing behavior rather than content. Analyzing Reddit communities and the news domains they link to, researchers built bipartite \textit{information diet} networks connecting subreddits to news sources, revealing clear partisan clustering \cite{cinelli2025politosphere,waller2021quantifying}. Liberal and conservative communities initially share overlapping domains but their media ecosystems diverge as elections approach, with far-right fringe communities aligning closely with conservative news source clusters \cite{cinelli2025politosphere,cinelli2021echo}. Mainstream outlets appear broadly across communities of both political orientations, while hyperpartisan sources circulate almost exclusively within their partisan in-group \cite{weld2021political,grinberg2019fake,guess2019less}---a pattern replicated in Facebook exposure studies showing asymmetric ideological segregation in news consumption \cite{gonzalezbailon2023asymmetric,bakshy2015exposure}. Audience-derived metrics such as the partisan share of a source's social traffic have also been used to operationalize media bias independently of content \cite{weld2021political,chipidza2022ideological}.

These findings establish that polarization manifests in audience behavior as clearly separated source clusters, and that source credibility and partisan valence are empirically correlated. This paper takes the converse approach. Rather than inferring cross-source differences from how audiences consume news, we derive them directly from news sources' reporting, anchoring the analysis in claim-level content rather than downstream audience behavior. This independence from social data allows us to measure cross-source disagreement for topics with low social media salience, and to identify the claims that drive it.

\section{Methods}

\begin{figure*}
    \centering
    \includegraphics[width=1\linewidth]{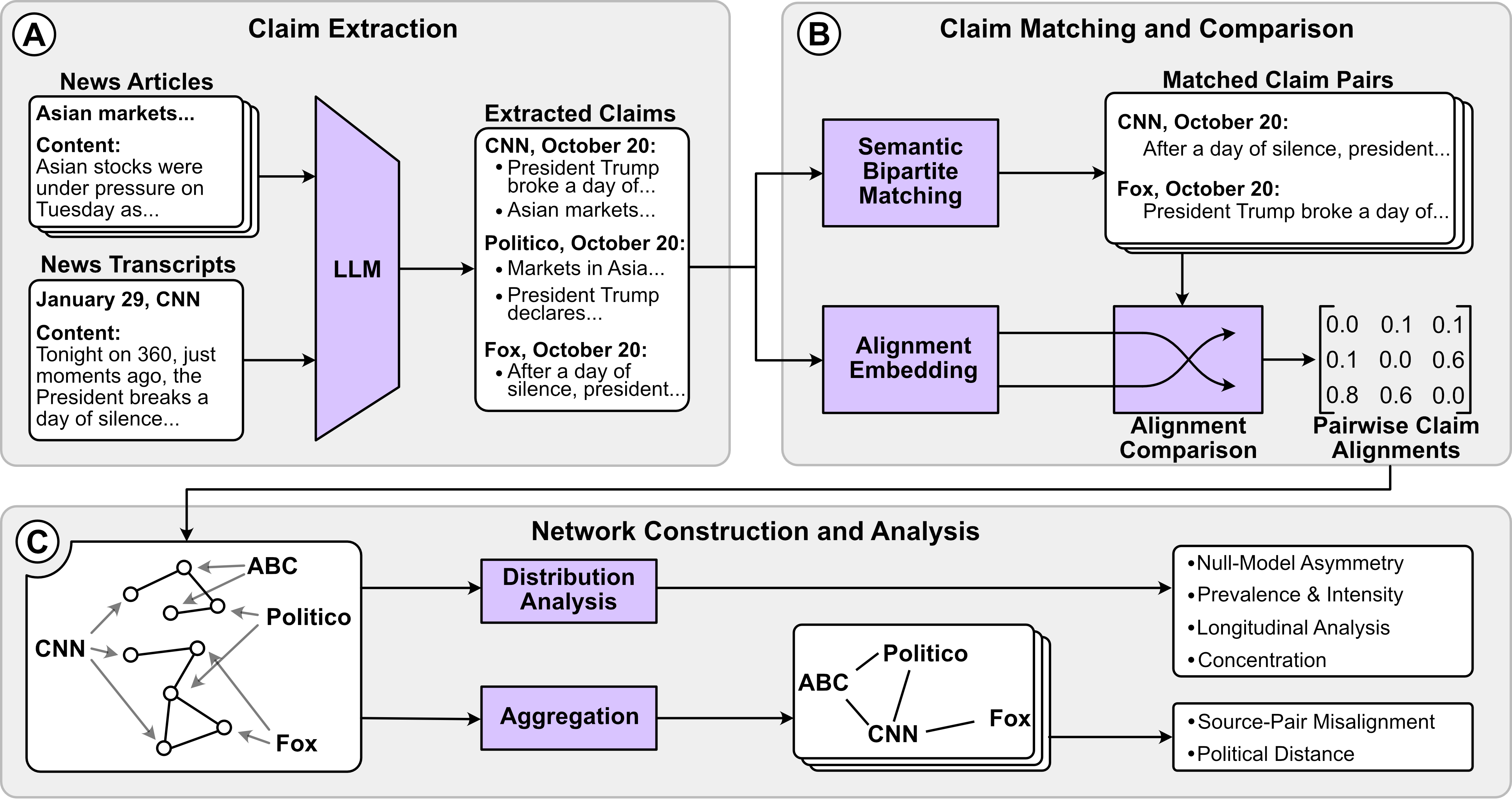}
    \caption{\textbf{Overview of the end-to-end methodology.} Processes are denoted by purple blocks. (A) We use an LLM to extract individual claims and topics from heterogeneous news inputs, producing a set of outlet-tagged claims. (B) We match claims across outlets with semantic bipartite matching, encode matched pairs with an alignment embedding, and compute pairwise claim-alignment scores. (C) We use these scores to build a weighted claim-level network, analyze the distribution of claim misalignment (asymmetry against a null model, prevalence and intensity, longitudinal variation, and concentration), and aggregate to a source-level network that we compare with external political bias ratings.}
    \label{fig:block-diagram}
\end{figure*}

We develop an adaptable data processing pipeline that measures the disagreement between semantically similar claims from news sources by extracting, matching, and comparing individual assertions across heterogeneous news content. Figure \ref{fig:block-diagram} summarizes the overall data processing pipeline, which consists of three main steps. First, we use an LLM-guided summarization and claim extraction step to extract individual claims contained within each news item relevant to a given topic. Second, we use a \textit{semantic embedding} approach to identify and match claims between different news items that are semantically similar and likely to contain the news items' stance on the same real world event. We then compare \textit{alignment} between the news claims using a separate alignment embedding that yields an inflated embedding separation for claims with differing stances. Finally, we define a claim \textit{misalignment} score for each matched claim pair from its similarity and alignment scores, measured relative to a calibrated alignment baseline. This process admits a distance graph between all news claims, which we analyze for its distributional and longitudinal characteristics.

\subsection{Claim Extraction}
The first stage of the news processing pipeline extracts individual claims from raw news content. For each source $s_i$, topic $k$, and time period $t$, we collect the full set of relevant documents---comprising both online news articles and broadcast transcripts. We denote this document set as $D_{s_i}^{(k,t)}$. Subsequently, we process each document $d \in D_{s_i}^{(k,t)}$ through a GPT-5-mini large language model tasked with extracting a set of atomic claims. Each atomic claim is a self-contained factual or interpretive assertion that can be independently evaluated for agreement or disagreement with claims from other sources. The model is prompted to decompose the narrative content of each document into these minimal units, stripping away rhetorical framing to isolate the underlying assertions. We include the prompting details for each topic in the supplementary information.

For broadcast transcripts, which carry speaker labels preceding dialog segments, the extraction procedure extracts only the segment that is relevant to the analysis topic. For online articles, claims are extracted from the article body text. The output of this stage is, for each source, topic, and time period, a structured claim set:
\begin{equation}
    \mathcal{C}_{s_i}^{(k,t)} = \{q_1, q_2, \ldots, q_{N_i}\},
\end{equation}
where each $q_n$ is an atomic claim extracted from the documents of source $s_i$ on topic $k$ during period $t$. These claim sets serve as the inputs to the matching and comparison stage.

\subsection{Claim Matching and Comparison}

Given the extracted claim sets from all sources on a shared topic, the second stage identifies which claims address the same underlying event or assertion across different sources (claim matching), and then quantifies the degree of alignment between matched claims (claim comparison). For each source pair $(s_i, s_j)$ on topic $k$ and time period $t$, we match claims across $\mathcal{C}_{s_i}^{(k,t)}$ and $\mathcal{C}_{s_j}^{(k,t)}$ by identifying pairs that refer to the same underlying event, entity, or factual question. To do so, we embed each claim $q$ into a dense vector representation $\mathbf{z}_q$ using the $384$ dimensional pre-trained sentence embedding model \textit{all-MiniLM-L6-v2}\footnote{Available from https://huggingface.co/sentence-transformers/all-MiniLM-L6-v2} and compute pairwise cosine similarities between claims from the two sources:
\begin{equation}
    d_{s}(q_a, q_b) = \frac{\mathbf{z}_{q_a} \cdot \mathbf{z}_{q_b}}{\|\mathbf{z}_{q_a}\| \, \|\mathbf{z}_{q_b}\|}, \quad q_a \in \mathcal{C}_{s_i}^{(k,t)},\; q_b \in \mathcal{C}_{s_j}^{(k,t)}.
\end{equation}
We then solve a bipartite optimal matching problem over this similarity matrix to obtain a set of matched claim pairs $\mathcal{M}_{ij}^{(k,t)}$, subject to a minimum similarity threshold $\tau = 0.75$ to exclude spurious matches. Claims that fall below the threshold remain unmatched. Bipartite matching, in lieu of direct thresholding, ensures that for each source pair, each claim matches another unique claim. With this approach, overly general claims---those that match well with multiple different claims in the other source---do not get over-expressed in the analysis.

For each matched pair $(q_a, q_b) \in \mathcal{M}_{ij}^{(k,t)}$, we quantify the alignment between the two claims using a separate alignment embedding model \textit{StanceAware-SBERT}\footnote{Available from
\url{https://huggingface.co/vahidthegreat/StanceAware-SBERT}}, fine-tuned such that claims expressing opposing or contradictory stances are mapped to distant regions of the embedding space---yielding low cosine similarity $d_\alpha$---even if they are semantically related. Concretely, we embed each claim under this model and compute the pairwise cosine similarity between matched claims. That is
\begin{equation}
    d_\alpha(q_a, q_b) = \frac{\mathbf{u}_{q_a} \cdot \mathbf{u}_{q_b}}{\|\mathbf{u}_{q_a}\| \|\mathbf{u}_{q_b}\|}, \quad q_a \in \mathcal{C}_{s_i}^{(k,t)},\; q_b \in \mathcal{C}_{s_j}^{(k,t)},
\end{equation}
where $\mathbf{u}_q$ denotes the alignment embedding of claim $q$. For each pair of news items from different sources, we average $d_s$ and $d_\alpha$ over their matched claims. We refer to such a pair of news items, scored by these averages, as a matched pair or claim pair.\ednote{todo. Correct this in code comments before submission}

Because the similarity and alignment scores come from different embedding models, they need not share a scale. Namely, among matched claim pairs, the mean alignment score at a given similarity lies below the line $d_\alpha = d_s$ across the entire range of $d_s$, and increases with $d_s$ at a slope well below one (SI Appendix, Fig.~S1). Moreover, since claim pairs enter the analysis only above the similarity threshold, selection favors claim pairs whose similarity score is inflated by noise, so that the uncalibrated difference $d_s - d_\alpha$ is biased upward even for claims that agree. We therefore define the \textit{claim misalignment score} relative to a calibrated alignment baseline $h$, that is
\begin{equation}
    d_m(q_a, q_b) = h\big(d_s(q_a, q_b)\big) - d_\alpha(q_a, q_b), \quad h(s) = a + b\,s,
\end{equation}
where $a$ and $b$ are estimated jointly with the misalignment model of Study 2 (SI Appendix, Table~S2). The uncalibrated difference $d_s - d_\alpha$ is the special case $a = 0$, $b = 1$. The misalignment score is positive when the alignment of two topically proximate claims falls below what their similarity predicts, and near zero when the two claims are aligned. We use \textit{claim disagreement} to refer to the substantive relation between two claims, and \textit{misalignment} to refer to the measured score. Because errors of the alignment embedding also enter the misalignment score, misalignment is an upper bound on claim disagreement.

\subsection{Network construction}
For each source pair $(s_i, s_j)$, topic $k$, and time period $t$, the claim-matching and comparison stage yields a set of matched claim pairs $\mathcal{M}_{ij}^{(k,t)}$ accompanied by pairwise misalignment scores $d_m(q_a, q_b)$. We organize these pairwise measurements into a two-level network structure that supports both fine-grained claim-level analysis and aggregate source-level comparison.

At the claim level, we construct a weighted graph $G^{(k,t)} = (V^{(k,t)}, E^{(k,t)})$ in which each node $q \in V^{(k,t)}$ corresponds to an individual extracted claim tagged with its originating source, and each edge $(q_a, q_b) \in E^{(k,t)}$ corresponds to a matched claim pair from $\mathcal{M}_{ij}^{(k,t)}$ for some source pair $(s_i, s_j)$. Edges are weighted by the misalignment $d_m(q_a, q_b)$ between the claims. As matched pairs are produced under a similarity threshold, $\tau = 0.75$, and a bipartite uniqueness constraint, the resulting graph is sparse. Namely, each claim is incident only to its semantically comparable counterparts in other sources, and claims that find no cross-source match remain isolated. The graph is naturally disjoint across topics and across non-overlapping time periods, since matching is performed only within $(k, t)$ cells.

At the source level, we aggregate the claim-level graph into a weighted source network $\bar{G}^{(k,t)}$ whose nodes are the news outlets and whose edges encode the average claim-level (mis)alignment between each source pair. Concretely, the edge weight between $s_i$ and $s_j$ is given by the mean of $d_m(q_a, q_b)$ over $\mathcal{M}_{ij}^{(k,t)}$. This aggregation produces, for each topic and time period, a weighted graph over the news sources in our corpus. Feeds of the same outlet are merged, and source pairs with fewer than $30$ claim pairs are excluded. The claim-level graph supports the distributional analyses in Studies 1, 2, and 5, where edge weights are treated as samples from a population-level misalignment distribution. Indexing by $t$ further enables the longitudinal analysis in Study 3, where claim-level edge weights are partitioned by month to track temporal variation in misalignment. The source-level graph supports the ideological-position analysis in Study 4, where mean misalignment between source pairs is compared with their political distance using a Mantel test.

\section{Data}
\paragraph*{LexisNexis}
For our experiments, we construct a news dataset from content retrieved from LexisNexis\footnote{https://www.lexisnexis.com/en-us}, a licensed aggregation and indexing platform that provides searchable access to broadcast transcripts and online news articles from major U.S. media organizations. The database functions as a text-based archival repository rather than a live streaming service, and academic, legal, and policy researchers use it widely. The dataset consists of full-text television news transcripts and online news articles.

To promote balance and reduce systematic bias in source selection, we chose outlets with reference to the Ad Fontes Media Bias Chart \cite{adfontesmedia_methodology}, which maps media organizations along two dimensions: political ideology and credibility. This mapping produces a parabolic distribution, in which more credible news sources cluster near the ideological center, while less credible media appear further toward the ideological extremes. To cover a wide spectrum of political ideology and credibility, while also ensuring sufficient news coverage for adequate statistical power, we include $16$ news sources.
By anchoring selection to mainstream outlets that differ in ideological orientation, we ensure that the resulting data reflect structured variety in perspective, while also preserving comparability in terms of journalistic standards. This design choice supports balanced cross-network analysis and mitigates the risk that observed differences stem primarily from asymmetries in source reporting topics and interests rather than substantive framing variation.

\begin{table}[t]
    \centering
    \begin{tabular}{l|r r r}
    \textbf{Source} & \textbf{Climate Ch.} & \textbf{Abortion} & \textbf{Election Fr.} \\ \hline
    AP News Embargoed Data& 20,109 & 12,605 & 7,401 \\
    AP News International & 17,430 & 9,757 & 5,771 \\
    ABC News Transcripts & 1,630 & 1,382 & 457 \\
    CNN Wire & 10,781 & 5,702 & 3,479 \\
    CNN International & 8,990 & 2,942 & 3,259 \\
    CNN Transcripts & 11,037 & 5,240 & 10,043 \\
    Forbes & 2,736 & 886 & 656 \\
    Fox News Network & 4,737 & 3,401 & 3,753 \\
    MSNBC & 558 & 1,003 & 640 \\
    Politico & 2,963 & 2,445 & 1,176 \\
    The Hill & 533 & 263 & 104 \\
    Newsweek & 2,476 & 2,328 & 1,494 \\
    The New York Post & 1,147 & 1,145 & 300 \\
    The Washington Times & 2,822 & 2,639 & 1,066 \\
    USA Today & 3,017 & 3,062 & 1,033 \\
    Axios & 3,381 & 1,675 & --- \\
    Los Angeles Times & 2,127 & 1,121 & 347 \\
    The New York Times & --- & --- & 5,028 \\
    Wall Street Journal & 135 & 95 & 13 \\
    \hline
    \textbf{Total} & 96,609 & 57,691 & 46,020 \\
    \end{tabular}
    \caption{\textbf{Number of individual news items from each LexisNexis feed.} \ednote{Fix table S1 listing The Washington Post.}}
    \label{tab:data breakdown}
\end{table}

The outlets listed in Table \ref{tab:data breakdown} collectively span a meaningful range of the ideological spectrum, as mapped by Ad Fontes Media. Near the ideological center, AP News and USA Today rank among the most credible sources for news reporting, while The Wall Street Journal occupies a centrist-to-slightly-right zone with generally high credibility ratings. Left-of-center outlets are well represented through CNN, ABC News, MSNBC, The New York Times, the Los Angeles Times, Newsweek, and Politico, though credibility varies across these outlets depending on whether content reflects straight reporting or opinion programming. On the right-of-center side, the dataset includes Fox News, The New York Post, The Washington Times, and Forbes, with credibility again varying by format. The Hill and Axios tend to cluster near the center with relatively high fact-reporting scores. Taken together, the selected outlets provide ideological breadth---from moderate left to moderate right---while remaining within the bounds of mainstream, professionally operated news organizations that represent the majority of traditional news consumption in the U.S. As a result, the dataset captures structured ideological diversity within comparable credibility categories, enabling cross-network framing comparisons while minimizing distortion from low-credibility or hyper-partisan sources. Any remaining imbalance primarily depends on the available document volume and program type rather than the categorical placement of outlets. Table~\ref{tab:data breakdown} lists the LexisNexis feeds from which documents were retrieved. Feeds of the same outlet (e.g., CNN Wire, CNN International, and CNN Transcripts) are merged into a single news source for the source-level analysis, and news sources without matched claim pairs on a topic are excluded from it, leaving $14$, $14$, and $12$ news sources for Climate Change, Abortion, and Election Fraud.

\paragraph*{Temporal Coverage}

LexisNexis maintains ongoing content ingestion through licensed publisher feeds. Publishers generally add television transcripts within the same day or within 24--48 hours after broadcast, depending on the source and contractual arrangements. The platform typically ingests online news articles in near-real-time or daily form.
The database also incorporates publisher-issued corrections or updates after initial ingestion, meaning that document text may reflect post-publication revisions. The temporal coverage of our dataset covers exactly one year around relevant events, enabling longitudinal analysis of media framing and discourse.

The dataset for each topic is organized into fixed calendar intervals, each selected as the year-long window contained within years $2020-2022$ with maximal news output. These intervals coincide with a major event or policy development relevant to the three topics. We choose
\begin{enumerate}
    \item  May $1$, $2021$ to Apr. $30$, $2022$ for Climate Change--- a time frame that includes unusual temperature fluctuations  \cite{ipcc2022technicalsummary},
    \item Jan. $1$, $2022$ to Dec. $31$, $2022$ for Abortion--- a time frame including the Supreme Court ruling on \textit{Dobbs v. Jackson}, which overturned  \textit{Roe v. Wade} \cite{Dobbs2022},
    \item Jul. $1$, $2020$ to Jun. $30$, $2021$ for Election Fraud--- a time frame that includes the $2020$ U.S. presidential election.
\end{enumerate}
This event-driven selection ensures that each interval captures a period of elevated media attention in which cross-source framing variation is both detectable and substantively interpretable. Because intervals are defined around events rather than arbitrary calendar boundaries, the temporal structure between claims reflects similar editorially significant periods rather than uniform longitudinal sampling.

\paragraph*{Topic Selection}

Our analysis focuses on three topics: Climate Change, Abortion, and Election Fraud. These topics were selected to span distinct news coverage domains---environmental, social, and electoral---ensuring that any framing patterns we find are not specific to a single issue. Because each topic involves different actors and political debates, comparing framing across sources reflects substantive variation rather than the dynamics of any one controversy.

The topics were also selected on the basis of sustained, high-volume media coverage across news outlets. Framing differences between sources are most observable and analytically meaningful during periods of concentrated coverage. Particularly, high-volume events generate sufficient content from each outlet to support statistically meaningful pairwise comparisons. Outside such periods, many source-topic cells contain too few documents for reliable estimation. Further, major events force outlets to adopt explicit editorial positions, making latent framing choices visible in ways that routine coverage does not. We therefore assume that measurable shifts in media framing occur during such events, and that intervening low-coverage periods contribute comparatively little to framing dynamics.

\section{Results}
\subsection{Study 1: Claim Misalignment is Asymmetric}
\begin{figure*}
    \centering
    \includegraphics[width=1\linewidth]{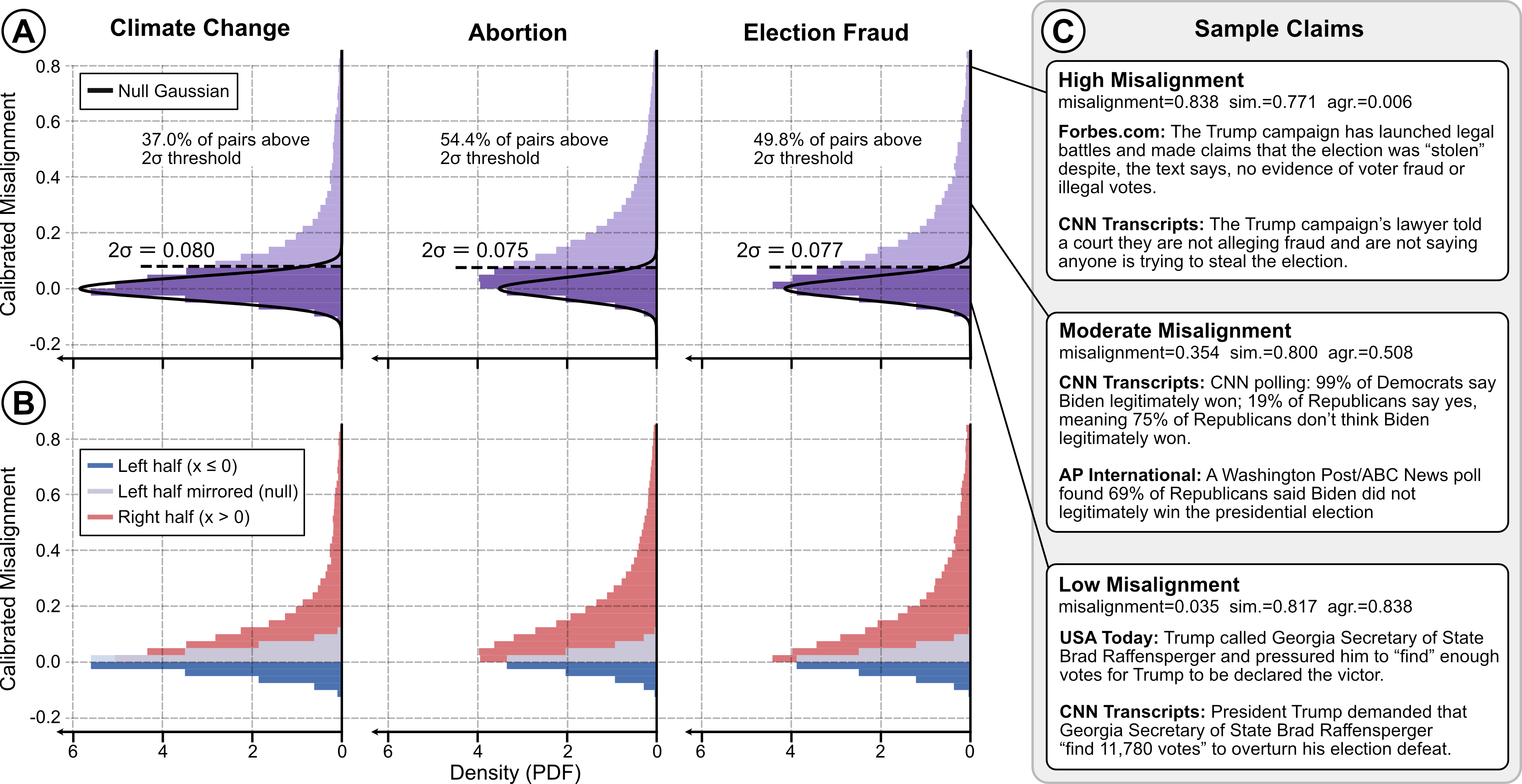}
    \caption{\textbf{Distribution of calibrated misalignment across three topics, with null model comparison and representative examples.} (A) Histograms of calibrated misalignment $h(d_s)-d_\alpha$ for Climate Change, Abortion, and Election Fraud. The null Gaussian is centered at zero with $\sigma$ estimated from the left half of the distribution reflected about zero, and scaled to the mass of the reflected left half. The dashed line marks the $2\sigma$ threshold, and the percentage of article pairs exceeding it is annotated for each topic. (B) The same distributions split into the left half ($x \le 0$, dark blue) and right half ($x > 0$, red), with the left half mirrored about zero (light, null), all on the density scale of the full distribution. Red extending beyond the mirrored half is misalignment not attributable to symmetric scoring variance. (C) Representative matched claim pairs from Election Fraud at high, moderate, and low calibrated misalignment, computed from each claim pair's similarity and alignment scores (panels A--B show article-pair scores). High scores can arise from claims reporting different aspects of the same event, as in the top example, rather than from direct contradiction.}
    \label{fig:aggreagete_claims}
\end{figure*}
We assess whether misalignment between news claims presents a distribution that cannot be explained solely through measurement variance. Under the null hypothesis that all news sources provide aligned reporting of real-world facts, the alignment score of each claim pair equals the calibrated alignment baseline $h(d_s)$ up to symmetric measurement noise. Therefore the misalignment $d_m(q_a, q_b)$ of Eq.~(4) presents a distribution centered around $0$. Deviations from this distribution that cannot be explained by natural scoring variance indicate the existence of claim-level misalignment---cases where sources covering semantically similar events nonetheless diverge in their factual framing.

We model the null distribution of $d_m(q_a, q_b)$ as a zero-centered Gaussian, fit to the empirical distribution by reflecting the negative half about zero. This construction isolates the component of the distribution attributable to symmetric measurement noise, and yields a topic-specific threshold $2\sigma$ beyond which misalignment is unlikely to arise by chance. The fraction of claim pairs exceeding this threshold is substantial across all three topics---$37.0\%$ for Climate Change, $54.4\%$ for Abortion, and $49.8\%$ for Election Fraud, compared with $15.0\%$, $27.3\%$, and $24.3\%$ under the uncalibrated difference. This indicates that a substantial fraction of claim pairs exhibits misalignment beyond symmetric scoring noise. The $2\sigma$ threshold serves mainly as a descriptive summary of this asymmetry.

The estimated variances of the null Gaussian fits are consistent across topics, and fall within $6\%$ of one another. This indicates that the incidental discrepancy between similarity and alignment measurements is largely topic-agnostic, and reflects systematic properties of the embedding process rather than topic-specific signals. Despite consistency in the null, the tail probabilities vary substantially across topics. The tail mass---the fraction of pairs exceeding the $2\sigma$ threshold---is therefore a topic-sensitive quantity that captures the degree to which a given subject elicits misalignment beyond what the measurement process alone can explain. That Abortion and Election Fraud exhibit markedly higher tail mass than Climate Change suggests these topics are more susceptible to framing-level divergence across news sources, consistent with their higher degree of political contestation.

To further validate this finding without parametric assumptions, we examine the asymmetry of the empirical distribution directly. Under the null, the distribution of $d_m(i,j)$ should be symmetric about zero, so any rightward skew in excess of the mirrored left half constitutes evidence of misalignment. As shown in Fig. \ref{fig:aggreagete_claims}, a consistent right-tail excess is observed across all three topics, corroborating the Gaussian threshold analysis.

\subsection{Study 2: Claim Misalignment Separates into Prevalence and Intensity}

A purely statistical analysis such as the one we present in Study 1 is susceptible to inaccuracies within the measurement method, and cannot quantify the distribution of latent misalignment between news sources accurately without a mechanism to correct for measurement error. In Study 2, we fit parametric generative models to the aggregate claim-level misalignment distributions across all three topics. We fit all models to the calibrated misalignment score of Eq.~(4). The calibration parameters and the corresponding fits to the uncalibrated difference $d_s - d_\alpha$ are reported in SI Appendix, Table~S2.

As a baseline, we begin with the standard Exponential-Modified Gaussian (EMG) distribution, which is a commonly used model for exponentially distributed data, with a Gaussian additive observation noise. That is, in the standard EMG model each observed data $X$ has the distribution
\begin{equation}
    X = Z + W, \quad Z\sim Exp(\lambda), \; W\sim{\mathcal{N}(0,\sigma^2)},
\end{equation}
Here, the Gaussian component $W$ captures symmetric measurement noise around zero, and the exponential component $Z$ models the latent one-sided misalignment excess, attributable to genuine cross-source disagreement. Under this model, the natural choice for a \textit{total mean misalignment} metric is the total expected value of the misalignment excess $E[Z] = 1/\lambda$, which is also equal to the Wasserstein-1 distance between the latent misalignment $Z$ and a point mass distribution located at $0$, representing how distant the distribution of the misalignment excess is to an ideal zero-misalignment case.

The fitted parameters reveal topic-level structure. For Climate Change, $\lambda = 6.75$ yields $E[Z] = 0.148$. For Abortion and Election Fraud, $\lambda = 5.78$ and $\lambda = 5.53$, with total mean misalignment $E[Z] = 0.173$ and $E[Z] = 0.181$, respectively. Under the standard EMG, however, the fitted noise standard deviations differ by $44\%$ across topics ($\sigma = 0.023$, $0.033$, and $0.028$).

\begin{figure*}
    \centering
    \includegraphics[trim={0 0 0 0cm},clip,width=1\linewidth]{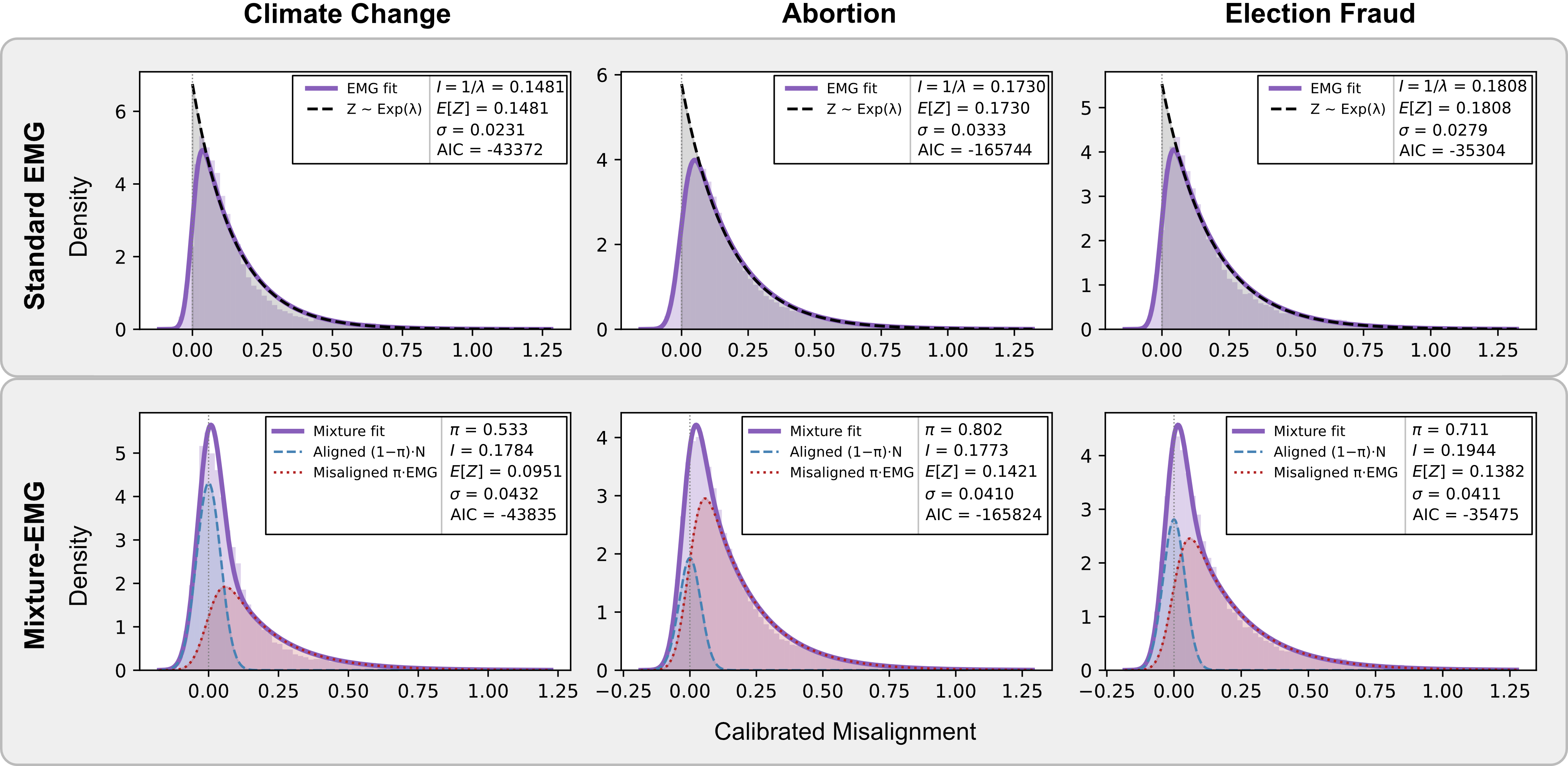}
    \caption{\textbf{Claim-level misalignment distributions and model comparison across topics.} (Top row) Empirical distributions of pairwise misalignment scores for Climate Change, Abortion, and Election Fraud, fit with the standard EMG model (solid purple) alongside the fitted latent exponential density (dashed). (Bottom row) Mixture-EMG fits to the same distributions, decomposing each into an aligned subpopulation (dashed blue, weighted by $1-\pi$) and a misaligned subpopulation (dotted red, weighted by $\pi$). Estimated prevalence $\pi$, intensity $\mathcal{I}$, and noise scale $\sigma$ are reported in each panel.}
    \label{fig:misalignment}
\end{figure*}

Under the calibrated baseline, the standard EMG fits the misalignment distribution closely (Fig.~\ref{fig:misalignment}), yet it suffers from a structural limitation, opening the possibility for improvement. The standard EMG assigns $Z > 0$ almost surely, meaning that the model assumes each claim pair carries nonzero latent misalignment. In reality, a portion of pairs tend to be closely aligned, or semantically identical. Therefore, a model in which a fraction of claim pairs carries zero latent misalignment, so that their observed misalignment reflects measurement noise $W$ alone, is more plausible. The standard EMG model has no mechanism to represent this and therefore cannot separate how often claim pairs are misaligned from how strongly. The exponential component is consequently forced to absorb mass that properly belongs to an aligned subpopulation, over-estimating the total mean misalignment $E[Z]$.

To obtain a more grounded model, we introduce the \textit{Mixture-EMG}, a modification on the standard EMG model which replaces the exponential latent variable with a zero-inflated exponential,
\begin{equation}
    Z\sim(1-\pi)\delta_0 +\pi Exp(\lambda),
\end{equation}
so that $\pi \in (0,1)$ is the \textit{prevalence} of misaligned claim pairs, and $\lambda \in (0,\infty)$ governs the magnitude of misalignment among those pairs. With this replacement, the full Mixture-EMG model then becomes $X = Z + W$ with $W\sim{\mathcal{N}(0,\sigma^2)} $ as before. The resulting distribution of the observations $X$ in the Mixture-EMG model presents as a convex mixture of an EMG distribution and a Gaussian distribution.

The mixing structure directly encodes the hypothesis motivating this analysis: with probability $1-\pi$ a claim pair's latent misalignment is zero and $X$ reduces to pure Gaussian noise, and with probability $\pi$ it carries latent misalignment drawn from $\text{Exp}(\lambda)$. We prove in the Supporting information that the parameter triple $(\pi,\lambda,\sigma)$ is identifiable from the distribution of $X$, with each parameter leaving a distinct signature in the characteristic function of the observed scores. The decomposition is therefore statistically well-posed, and the parameters are uniquely determined by the distribution of misalignment scores.

The Mixture-EMG admits a natural decomposition of misalignment into two interpretable quantities. We define \textit{misalignment prevalence} as $\pi$, the fraction of claim pairs carrying any latent misalignment. We define \textit{misalignment intensity} as $\mathcal{I} = 1/\lambda$, the expected magnitude of misalignment conditional on non-zero misalignment. The \textit{total mean misalignment} is then
\begin{equation}
    E[Z] = E[X] = \pi/\lambda = \pi\mathcal{I},
\end{equation}
the prevalence-weighted mean misalignment. This decomposition is substantively useful because two topics can share the same $E[Z]$ while differing sharply in character: one may be widespread-but-mild (high $\pi$, high $\lambda$) and another rare-but-severe (low $\pi$, low $\lambda$).

The Mixture-EMG fits better than the standard EMG across all three topics with AIC improvements of $463$ for Climate Change, $80$ for Abortion, and $171$ for Election Fraud. These improvements are modest, particularly for Abortion, yet the Mixture-EMG model remains favorable, even after correcting for the increase in the number of model parameters from four to five. The estimated prevalence of fitted Mixture-EMG models is $\pi = 0.533$ for Climate Change, $\pi = 0.802$ for Abortion, and $\pi = 0.711$ for Election Fraud. These values include many claim pairs with small latent misalignment, which are difficult to separate from measurement noise, and prevalence depends on the alignment baseline: under the uncalibrated difference $d_s - d_\alpha$, the same model yields $\pi = 0.199$, $0.434$, and $0.358$ (SI Appendix, Table~S2 \ednote{CHECK THIS TABLE NUM AFTER FINAL EDITS}). Under both baselines, Climate Change exhibits the lowest prevalence. Misalignment intensity, by contrast, is similar across topics, with $\mathcal{I} = 0.178$, $0.177$, and $0.194$, and the total mean misalignment is $E[Z] = 0.095$, $0.142$, and $0.138$ for Climate Change, Abortion, and Election Fraud. That is, the three topics differ mainly in how often claim pairs are misaligned, rather than in how strongly.

The noise scale $\sigma$ is larger under the Mixture-EMG than under the standard EMG, at $0.043$, $0.041$, and $0.041$ compared with $0.023$, $0.033$, and $0.028$ for Climate Change, Abortion, and Election Fraud. The standard EMG attributes part of the mass near zero to small latent misalignment, which narrows its noise component, whereas the Mixture-EMG assigns this mass to the aligned subpopulation. Under the Mixture-EMG, the noise scale is similar across topics, with $\sigma$ agreeing within $5\%$ across topics, consistent with measurement noise that is largely topic-agnostic.

\subsection{Study 3: Longitudinal Claim Misalignment Varies with News Events}
\begin{figure*}
    \centering
    \includegraphics[trim={0 0 0 0cm}, clip, width=\linewidth]{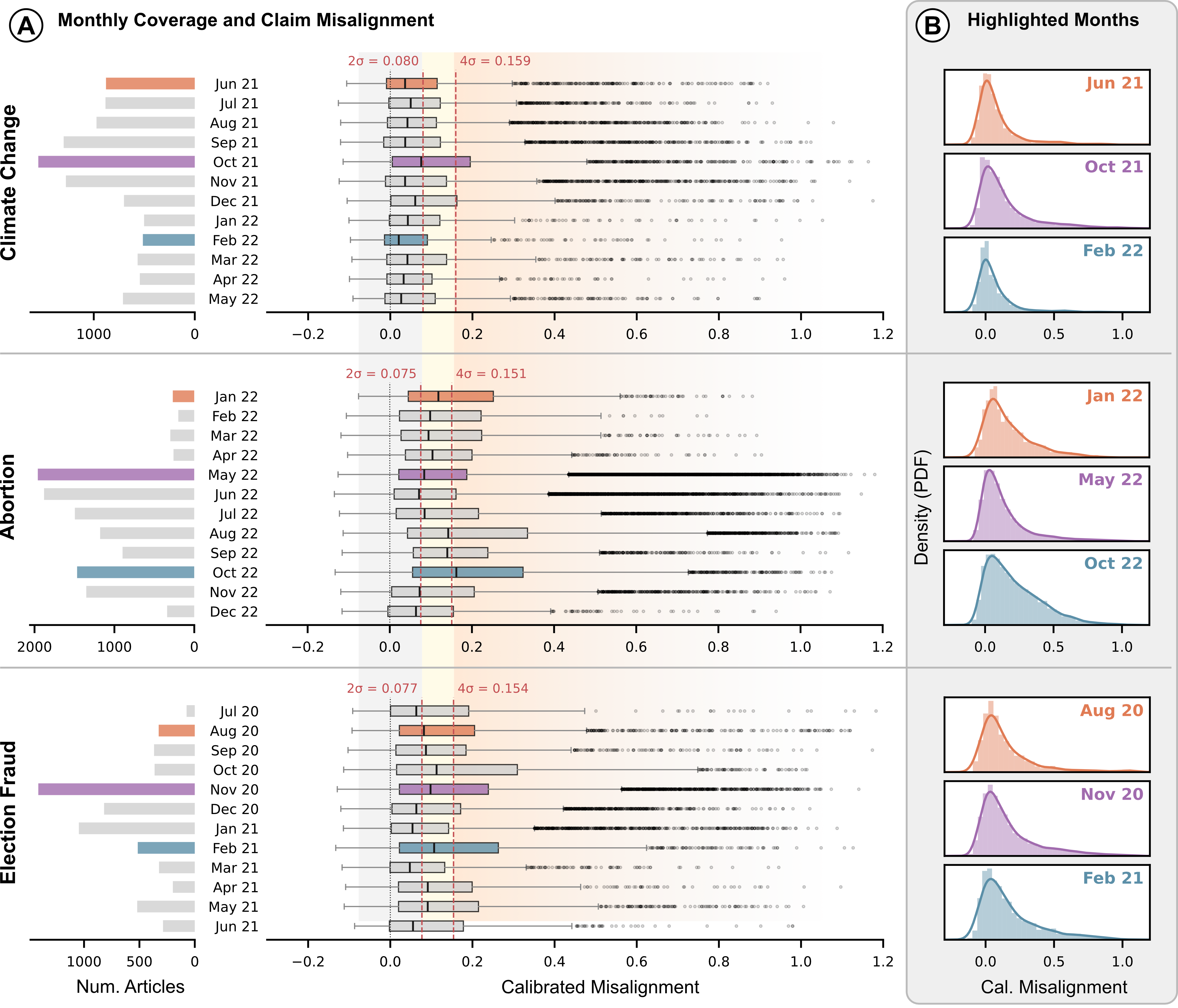}
    \caption{\textbf{Longitudinal claim misalignment across three contested topics over a 12-month period.} Each row corresponds to a topic (Climate Change, Abortion, and Election Fraud, top to bottom). (A) \textit{Left:} monthly article volume, with three highlighted months shown in color. \textit{Right:} horizontal box plots of the monthly misalignment score distribution (calibrated alignment baseline $-$ alignment score). Boxes span the interquartile range, whiskers extend to 1.5$\times$ IQR, and outliers are shown individually. Highlighted months are colored, and all others are shown in gray. Shaded bands mark misalignment within $\pm 2\sigma$ of zero (gray), between $2\sigma$ and $4\sigma$ (yellow), and beyond $4\sigma$ (orange), with $\sigma$ the null-model scale of Study 1. Dashed red lines give the exact per-topic thresholds. (B) Histograms and kernel density estimates of the misalignment score for the three highlighted months, illustrating variation in distributional shape across the year. Positive misalignment scores indicate article pairs whose alignment falls below what their similarity predicts.}
    \label{fig:longitudinal}
\end{figure*}

We examine whether claim-level misalignment between sources is a stable property or fluctuates with the volume and salience of news coverage over the course of a calendar year. For each of
three topics, we computed monthly distributions of the misalignment score across all co-covered claim
pairs and aligned these against monthly article volume as a proxy for coverage intensity, as shown in Fig.~\ref{fig:longitudinal}.

Across all three topics, the monthly misalignment distributions exhibit a consistent right-skewed profile: a sharp mode near zero with a long tail extending toward positive values, consistent with the asymmetry observed in Study 1. This structural shape is preserved regardless of variations in monthly coverage volume, suggesting that the shape of the misalignment distribution is a topic-level property rather than an artifact of sampling density.

Notable deviations from this baseline pattern coincide with periods of elevated or rapidly shifting coverage. For Climate Change, October, the month of highest coverage, shows the widest interquartile range, while February shows the narrowest. For Abortion, misalignment is higher overall, with the widest interquartile ranges in August and October. May, the month of highest coverage surrounding the leak of the draft \textit{Dobbs} opinion, has a narrower interquartile range but a dense tail of highly misaligned pairs. For Election Fraud, the widest spreads occur in October, preceding the election, and in February, while November, the month of highest coverage, shows a moderate spread with a dense right tail. Because the number of outlying pairs grows with coverage volume, the density of outliers in high-coverage months partly reflects sample size rather than a change in the shape of the distribution.

Together, these results suggest two distinct regimes of misalignment: a persistent background level of misalignment present across all months, and transient elevations coinciding with salient news events. The former indicates a stable baseline of misalignment, the latter indicates that it varies over time. These patterns are descriptive, and we do not test whether news events cause the observed changes.

\subsection{Study 4: Claim Misalignment Correlates with Source-Level Structure}
\begin{figure*}
    \centering
    \includegraphics[trim={0 0 0 0cm},clip,width=1\linewidth]{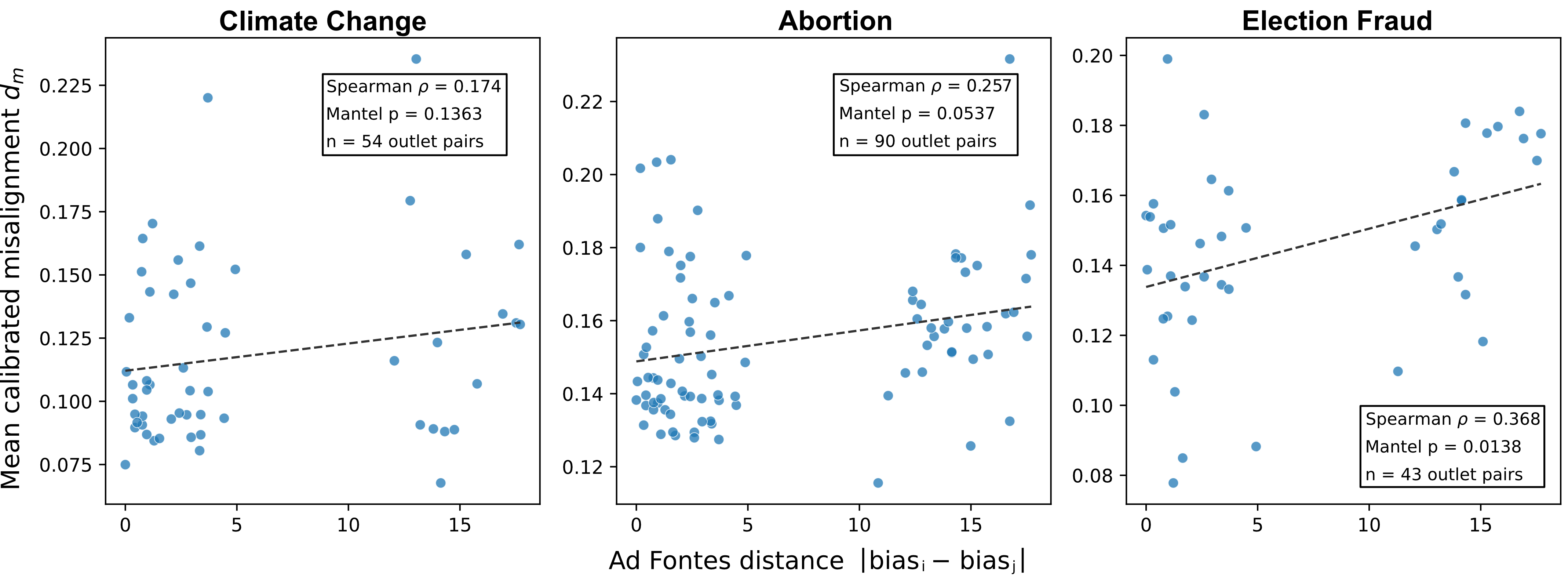}
    \caption{\textbf{Source-pair misalignment against political distance.} Each point is a pair of news sources, the horizontal axis is the absolute difference of their Ad Fontes political bias scores, and the vertical axis is the mean calibrated misalignment over all article pairs between the two sources. Feeds of the same outlet are merged, and source pairs with fewer than $30$ article pairs are excluded. Spearman correlations $\rho$ and Mantel permutation $p$-values ($9{,}999$ permutations of source labels) are reported in each panel. Dashed lines show least-squares fits for illustration, and inference is based on the Mantel test. The number of outlet pairs differs across topics because source pairs with fewer than $30$ article pairs are excluded.}
    \label{fig:news-credibility}
\end{figure*}

This study tests whether source-level misalignment scores, aggregated across claim pairs, are informative of established ideological positions of news sources. For the baseline ideological position data, we use the media-bias dataset from the Ad Fontes Media Group \cite{adfontesmedia_methodology}. This dataset contains expert-annotated news bias assessments for a large corpus of news sources, aggregated into a single political leaning score for each source, ranging from
$-42$ at the extreme left to $+42$ at the extreme right. The political leaning of all news sources within our corpus, as well as most mainstream news, falls into a range between $[-12, 12]$ spanning the moderate left to moderate right spectrum.

For each topic, we compute the mean misalignment between every pair of news sources and compare it with the absolute difference of their Ad Fontes scores (Fig.~\ref{fig:news-credibility}). Because source pairs that share a news source are not independent, we assess the Spearman correlation between the two with a Mantel test, which permutes source labels rather than source pairs. As claim-wise misalignment is a fundamentally different measure of cross-source divergence than human annotation, this analysis evaluates whether politically distant news sources tend to be more misaligned, and does not serve as a validation of claim misalignment as a precise ideological inference tool. Such validation would be difficult to achieve in principle: Ad Fontes scores are derived from human annotation of highly variable output, news sources shift in coverage emphasis over the year-long collection window and, with $n = 12$--$14$ news sources, any correlation analysis is sensitive to individual outliers.

The Spearman correlation between the political distance of two news sources and their mean misalignment is positive for all three topics: $\rho = 0.17$ for Climate Change ($p = 0.14$), $0.26$ for Abortion ($p = 0.054$), and $0.37$ for Election Fraud ($p = 0.014$). Permuting alignment scores across claim pairs reduces these correlations to between $-0.09$ and $0.03$, so the alignment scores carry source-specific structure. The association is nevertheless weak, and its statistical significance depends on how feeds are grouped into news sources: with feeds treated as separate sources, Climate Change and Abortion reach $p < 0.05$ and Election Fraud does not.

Taken together, these results indicate that aggregated claim misalignment is weakly, yet positively associated with the political distance between news sources. The aggregate misalignment score contains statistical information about news bias. We do not claim that the metric constitutes an independent measure of source bias. The external comparison is limited in scope given the small number of news sources and the noise inherent in the reference ratings, and its purpose is to act as a check for whether the misalignment scores recovered by our method agree with established ideological positions of news sources.

\subsection{Study 5: Claim Misalignment Is Concentrated in a Minority of Claim Pairs}

To evaluate how concentrated claim misalignment is, we compute the share of total mean misalignment retained after removing the most misaligned claim pairs. All three topics exhibit a monotonic reduction as tail pairs are removed. Under the fitted Mixture-EMG, removing the $10\%$, $20\%$, and $30\%$ most misaligned claim pairs retains $55\%$, $32\%$, and $16\%$ of total mean misalignment for Climate Change, $68\%$, $51\%$, and $37\%$ for Abortion, and $65\%$, $45\%$, and $31\%$ for Election Fraud, and half of the total is removed at $12\%$, $20\%$, and $17\%$ removal, respectively. Ranking claim pairs by their posterior expected misalignment gives empirical values within three percentage points of these.

The relative reduction curve depends only on the shape of the latent misalignment distribution, and not on its scale. Namely, for a purely exponential misalignment ($\pi = 1$), removing the $10\%$, $20\%$, and $30\%$ most misaligned claim pairs retains $74.4\%$, $59.8\%$, and $48.4\%$ of total mean misalignment for any intensity $\lambda$, and half of the total is removed at approximately $28.5\%$ removal. Zero inflation ($\pi < 1$) concentrates misalignment further, so that topics with lower prevalence, here Climate Change, exhibit more concentrated misalignment. Because the standard EMG corresponds to $\pi = 1$, these exponential values bound the concentration under either model. In all three topics, a minority of claim pairs carries a disproportionate share of total mean misalignment. Most of the strongly misaligned claim pairs, however, lie near the similarity threshold, where matched claims may share a topic without making the same assertion (SI Appendix).

\section*{Discussion}

This paper presents a claim-level statistical analysis of disagreement between news sources. In contrast to existing approaches, which largely rely on source-level measurement, we measure misalignment at the level of individual claim pairs and model its distribution directly. Applying this analysis across three politically distinct topics and $16$ mainstream U.S. news sources, we find that claim misalignment is concentrated: a minority of claim pairs carries a disproportionate share of total misalignment, and the topics differ mainly in how often claim pairs are misaligned rather than in how strongly. Aggregated to the source level, claim misalignment is positively but weakly associated with the political distance between news sources. Source-level scores, which summarize a news source's entire output, cannot represent this structure: they do not distinguish a small number of strongly misaligned claims from diffuse divergence across many claims, and they do not identify which claims are contested.

By shifting the unit of analysis from outlets to claims, we expose a more tractable target, one that is measurable and interpretable. The Mixture-EMG decomposition formalizes this intuition, decomposing the misalignment distribution into a topic-agnostic noise floor and a topic-sensitive exponential excess, and yielding a total mean misalignment with a Wasserstein interpretation that is directly comparable across topics.

Beyond these findings, the analysis is transferable to other settings. For studies that treat cross-source disagreement as a dependent variable, the claim-level approach offers a more sensitive and less confounded outcome measure than aggregate outlet scores. Because the Mixture-EMG decomposition separates a topic-agnostic noise floor from a misalignment excess, researchers can attribute changes in misalignment to specific events, claims, or interventions without that signal being absorbed into measurement variance, and can distinguish whether a shift reflects broader disagreement with high prevalence $\pi$, or more pronounced epistemic separation among disagreeing claims with high intensity $\mathcal{I}$. For studies where cross-source disagreement is an independent variable, the same pipeline supplies a claim-resolved exposure measure, allowing experimental and observational work to pinpoint which specific claims a given audience encounters. 

More generally, the methodology is not tied to the three topics or sixteen outlets examined here, as the extraction, matching, and alignment-scoring steps can be applied to any corpus of comparable texts, including domains with lower partisan valence, non-news settings such as scientific or legal discourse, or non-English media. We therefore encourage future work to adopt claim-level measurement not as a replacement for existing source-level analyses, but as a complementary instrument that exposes the structure of disagreement those analyses necessarily aggregate away.

Beyond its empirical and methodological contributions, this finding complements a long-standing distinction between first-level and second-level agenda-setting and its associated theory of issue framing \cite{mccombs1972agenda, mccombs2011news, entman1993framing}. First-level agenda-setting holds that media converge on which events and issues are made salient, while second-level agenda-setting and framing concern the attributes and interpretations attached to those issues. The first-level/second-level split is consistent with the distributional signature we recover. Namely, we find a broad base of aligned or weakly misaligned claim pairs alongside a concentrated set of strongly misaligned claim pairs. We do not classify claims as first- or second-order, so this correspondence is interpretive. With this caveat, the Mixture-EMG decomposition is consistent with the first-level/second-level distinction at the claim level, where the Gaussian noise component absorbs the consensus reporting predicted by first-level agenda-setting, while the exponential excess captures the framing-level divergence that framing theory locates as the principal site of cross-source contestation. Whereas prior framing analyses typically establish the existence of divergent frames through qualitative or coder-based content analysis on small samples, the claim-level analysis pipeline supplies a continuous, distributional measurement that is consistent with the framing-theoretic prediction and scales to the volume of modern news coverage.

Finally, under the assumption that audiences infer the ideological distance between news sources from the claims on which those sources diverge most, the concentration of misalignment suggests that such inferences may rest on a minority of contested claims. Testing this possibility would require coupling claim-level measurement with models of audience exposure and belief updating, which we leave to future work.

\subsection*{Limitations}
Several considerations bound the scope of our findings. First, the dataset we use is from LexisNexis, which indexes mainstream professionally operated outlets, so fringe, hyperpartisan, or non-English sources are absent. Whether levels of cross-source disagreement in the broader media ecosystem differ from those we report is an open empirical question, but our focus on mainstream outlets reflects the sources that reach the largest audiences and shape elite discourse. 

Second, the alignment scores come from an embedding model that we have not validated against human judgments for this corpus. Compatible claims can receive low alignment scores, for example when they report different aspects of the same event, and such errors enter the misalignment score, which is therefore an upper bound on claim disagreement. Relatedly, the estimated prevalence depends on the alignment baseline and on the similarity threshold. Permuting alignment scores across matched claim pairs yields similar prevalence and intensity estimates (SI Appendix), indicating that the decomposition primarily reflects the distribution of alignment among matched claims, and similarity serves mainly to select comparable claims and to reduce measurement noise.

Third, the three topics and their year-long windows were selected for their political salience and high coverage volume, which supports reliable claim extraction, and we did not analyze placebo periods. Whether the quantitative properties of the reduction curve generalize to domains with lower partisan valence, such as financial or foreign policy reporting, remains to be examined. Fourth, misalignment is highest for claim pairs just above the similarity threshold, where matched claims may cover different aspects of a story rather than make conflicting assertions, so part of the misalignment component may therefore reflect partial topical matches. Fifth, we analyze transcripts and article text only, and do not account for images, video, or the ordering of stories within a broadcast. Sixth, due to the limitations of query matching during dataset collection, the corpus may include occasional coverage of non-U.S. news. This is especially salient in the case of elections, as claims about overseas elections can be matched by similarity and scored as misaligned, increasing the apparent misalignment.

\showmatmethods{}

\dataavail Code implementing the claim extraction pipeline, claim matching, the zero-inflated mixture model, and all statistical analyses reported in this paper will be made publicly available upon publication. News articles and broadcast transcripts were collected via the LexisNexis API under a license that does not permit redistribution, so neither the source texts nor the extracted claims can be shared. Researchers with LexisNexis access can retrieve the corpus using the sources, search queries, and date ranges reported in Methods and SI Appendix. The derived article-pair similarity, alignment, and misalignment scores, together with source, topic, and date identifiers, will be made available upon publication.

\acknow{We thank Arash Amini for his invaluable advice and support throughout the early ideation stage of this project. This work was supported by Army Research Lab under grant number ARO W911NF-23-1-0317.}

\showacknow{

\noindent{\textbf{Disclosure of Delegation to Generative AI.}}
The authors declare the use of generative AI in the research and writing process. According to the GAIDeT taxonomy (2025), the following tasks were occasionally delegated to GAI tools under full human supervision:
\begin{itemize}
    \item Code generation
    \item Proofreading and editing
    \item Reformatting
\end{itemize}

The GAI tools used were: Claude Sonnet 4.6 and Claude Opus 5.5. Responsibility for the
final manuscript lies with the authors. GAI tools are not listed as authors and do not bear responsibility for the final outcomes.}

\bibliography{references}

\end{document}

%% file: arxiv_preamble.tex
\usepackage[letterpaper,top=0.8in,bottom=0.85in,left=0.65in,right=0.65in,columnsep=0.25in]{geometry}
\usepackage[utf8]{inputenc}
\usepackage[T1]{fontenc}
\usepackage{lmodern}
\usepackage{microtype}
\usepackage{amsmath,amsfonts,amssymb}
\usepackage{graphicx}
\usepackage[table]{xcolor}
\usepackage{booktabs,tabularx,array}
\usepackage{enumitem}
\usepackage{float}
\usepackage{ifthen,xifthen}
\usepackage{etoolbox}
\usepackage{textcomp}
\usepackage{url}
\usepackage{xurl}
\usepackage[small,labelfont=bf,labelsep=period,figurename=Fig.,skip=4pt]{caption}
\usepackage{authblk}
\usepackage[numbers,sort&compress,merge,round]{natbib}
\usepackage{jabbrv}
\usepackage[explicit]{titlesec}
\usepackage{fancyhdr}
\definecolor{linkblue}{RGB}{20,60,130}
\usepackage[colorlinks=true,allcolors=linkblue,hyperfootnotes=false]{hyperref}

\AtBeginEnvironment{tabular}{\fontsize{7.5}{9.5}\selectfont\setlength{\tabcolsep}{3pt}}

\titleformat{\section}{\normalfont\large\bfseries}{\thesection}{0.6em}{#1}
\titleformat{\subsection}{\normalfont\normalsize\bfseries}{\thesubsection}{0.6em}{#1}
\titleformat{\subsubsection}{\normalfont\normalsize\itshape}{\thesubsubsection}{0.6em}{#1}
\newcommand{\pnaddperiod}{\ifnum\spacefactor=3000 \else.\fi}
\titleformat{\paragraph}[runin]{\normalfont\normalsize\bfseries}{}{0em}{#1\pnaddperiod}
\titleformat{name=\section,numberless}{\normalfont\large\bfseries}{}{0em}{#1}
\titleformat{name=\subsection,numberless}{\normalfont\normalsize\bfseries}{}{0em}{#1}
\titlespacing*{\section}{0pt}{2.2ex plus 1ex minus .2ex}{1.0ex plus .2ex}
\titlespacing*{\subsection}{0pt}{1.8ex plus .8ex minus .2ex}{0.7ex plus .2ex}
\titlespacing*{\subsubsection}{0pt}{1.5ex plus .5ex minus .2ex}{0.5ex}
\titlespacing*{\paragraph}{0pt}{1.2ex plus .5ex minus .2ex}{0.6em}

\makeatletter
\let\ps@firststyle\ps@fancy   
\makeatother

\makeatletter
\renewcommand\@biblabel[1]{#1.}
\makeatother
\providecommand{\doi}[1]{}     

\renewcommand{\eqref}[1]{\textup{{\normalfont Eq.~(\ref{#1}}\normalfont)}}

\newboolean{shortarticle}
\newboolean{singlecolumn}
\newboolean{displaywatermark}
\newcommand{\templatetype}[1]{}
\newcommand{\Firstpage}{}
\newcommand{\Parasplit}{}

\newcommand{\abscontent}{}
\newcommand{\abscontentformatted}{}
\newcommand{\showmatmethods}{}
\newcommand{\matmethods}[1]{}
\newcommand{\leadauthor}[1]{}

\makeatletter
\def\pn@articletype{}\def\pn@dates{}\def\pn@sig{}\def\pn@keywords{}
\def\pn@contrib{}\def\pn@decl{}\def\pn@equal{}\def\pn@corr{}\def\pn@ack{}
\def\pn@abstract{}
\newcommand{\articletype}[1]{\def\pn@articletype{#1}}
\newcommand{\dates}[1]{\def\pn@dates{#1}}
\newcommand{\significancestatement}[1]{\def\pn@sig{#1}}
\newcommand{\keywords}[1]{\def\pn@keywords{#1}}
\newcommand{\authorcontributions}[1]{\def\pn@contrib{#1}}
\newcommand{\authordeclaration}[1]{\def\pn@decl{#1}}
\newcommand{\equalauthors}[1]{\def\pn@equal{#1}}
\newcommand{\correspondingauthor}[1]{\def\pn@corr{#1}}
\newcommand{\acknow}[1]{\def\pn@ack{#1}}

\RenewDocumentEnvironment{abstract}{+b}{\gdef\pn@abstract{#1}}{}

\newcommand{\pn@frontblock}[2]{%
  \par\noindent\textbf{#1}\enspace\ignorespaces#2\par}

\renewcommand{\maketitle}{%
  \twocolumn[{%
    \begin{center}
      \ifx\pn@articletype\@empty\else
        {\footnotesize\color{black!60}\pn@articletype\par}\vskip 0.6em
      \fi
      {\LARGE\bfseries\@title\par}\vskip 1.0em
      {\lineskip .4em\begin{tabular}[t]{c}\@author\end{tabular}\par}
      \ifx\pn@dates\@empty\else\vskip 0.6em{\footnotesize\pn@dates\par}\fi
    \end{center}
    \vskip 0.4em
    \begin{center}
    \begin{minipage}{0.9\textwidth}
      \small\setlength{\parskip}{0.55em}%
      \ifx\pn@abstract\@empty\else\pn@frontblock{Abstract.}{\pn@abstract}\fi
      \ifx\pn@sig\@empty\else\pn@frontblock{Significance Statement.}{\pn@sig}\fi
      \ifx\pn@keywords\@empty\else\pn@frontblock{Keywords:}{\pn@keywords}\fi
    \end{minipage}
    \end{center}
    \vskip 0.3em
    {\centering\rule{0.9\textwidth}{0.4pt}\par}
    \vskip 1.4em
  }]%
  \begingroup
    \let\thefootnote\relax
    \ifx\pn@equal\@empty\else\footnotetext{\pn@equal}\fi
    \ifx\pn@corr\@empty\else\footnotetext{\pn@corr}\fi
  \endgroup
  \thispagestyle{fancy}%
}

\newcommand{\dataavail}{%
  \par\vskip 1.5ex plus .5ex\small
  \noindent\textbf{Data, Materials, and Software Availability.}\enspace\ignorespaces}
\newcommand{\pn@endpara}[2]{%
  \par\vskip 1.2ex plus .5ex\noindent\textbf{#1}\enspace\ignorespaces#2\par}
\newcommand{\showacknow}{%
  \small
  \ifx\pn@ack\@empty\else\pn@endpara{Acknowledgments.}{\pn@ack}\fi
  \ifx\pn@contrib\@empty\else\pn@endpara{Author Contributions.}{\pn@contrib}\fi
  \ifx\pn@decl\@empty\else\pn@endpara{Competing Interests.}{\pn@decl}\fi
  \vskip 1.2ex plus .5ex}
\makeatother